\documentclass[11pt,a4paper]{article}
\usepackage[T1]{fontenc}
\usepackage[left=28mm,right=28mm,top=28mm,bottom=29mm,headheight=15pt,
            headsep=8mm,footskip=13mm]{geometry}
\usepackage{amsmath,amssymb,amsthm,mathtools}
\usepackage{newpxtext,newpxmath}
\usepackage{microtype,booktabs}
\usepackage[authoryear,round,sort]{natbib}
\usepackage{fancyhdr,xcolor}
\definecolor{ink}{HTML}{164F66}
\usepackage[pdfencoding=auto,bookmarksnumbered,breaklinks,
            colorlinks,linkcolor=ink,citecolor=ink,urlcolor=ink]{hyperref}
\hypersetup{pdftitle={A sharp crossing inequality for ordered p-values and the boundary FDR of the support line},
  pdfauthor={Chikun Li, Ziyi Zhen, Ming-Yu Deng},
  pdfsubject={Order statistics and multiple testing under positive regression dependence},
  pdfkeywords={order statistics, Simes inequality, positive dependence, multiple testing, boundary false discovery rate}}
\newtheorem{theorem}{Theorem}
\newtheorem{lemma}{Lemma}
\newtheorem{proposition}{Proposition}
\newtheorem{corollary}{Corollary}
\theoremstyle{remark}

\newcommand{\E}{\mathbb E}
\newcommand{\Prb}{\mathbb P}
\newcommand{\ind}{\mathbf 1}
\newcommand{\Bin}{\operatorname{Bin}}

\newcommand{\bfdr}{\operatorname{bFDR}}
\newcommand{\cross}{\mathcal C}
\newcommand{\doi}[2]{\href{https://doi.org/#1}{#2}}
\begin{document}
\thispagestyle{plain}
\pdfbookmark[0]{A sharp crossing inequality for ordered p-values and the boundary FDR of the support line}{paper}
\begin{center}
{\LARGE\bfseries\boldmath A sharp crossing inequality for ordered $p$-values\\[4pt]
and the boundary FDR of the support line\par}
\vspace{1.2em}
{\large Chikun Li\qquad Ziyi Zhen\qquad Ming-Yu Deng$^{*}$\par}
\medskip
Institute of Statistics and Applied Mathematics,\\
Anhui University of Finance and Economics, Bengbu 233030, China\par
\smallskip
{\small $^{*}$Corresponding author\enspace
\href{mailto:my_deng@stu.ecnu.edu.cn}{\texttt{my\_deng@stu.ecnu.edu.cn}}\par}
\end{center}
\begin{abstract}
Let $0<t_1<\cdots<t_n<1$ be critical values for ordered $p$-values.
Among superuniform $p$-values satisfying weak positive regression
dependence, independent uniforms maximize the probability that
$p_{(j)}\le t_j$ for some $j$ whenever $t_j/j$ is nonincreasing.
This covers concave sequences and some nonconcave ones. The proof replaces counts at successive thresholds, using discrete
convexity to retain all later constraints. For the support line
at level $\alpha$, with $n$ true nulls and $k$ unrestricted alternatives,
the boundary false discovery rate is the probability of making at least
one rejection and ending with a true null. Its exact maximum is
$1-(1-\alpha)(1-k\alpha/(n+k))^{n-1}$. Only the null vector must satisfy
the dependence assumption. A joint density with independent uniform
nulls attains the bound even under pointwise positive regression
dependence on every coordinate. Allowing conservative nulls makes the same maximum attainable
under mutual independence of all $p$-values.
\end{abstract}

\section{Introduction}\label{sec:intro}

Let $U_{(1)}\le\cdots\le U_{(n)}$ be ordered null $p$-values. A global
test rejects when $U_{(j)}\le t_j$ for at least one rank $j$.
For linear critical values $t_j=jt_n/n$, independent uniforms give
rejection probability $t_n$ \citep{simes}. The Simes inequality retains
$t_n$ as an upper bound under positive regression dependence. What replaces
this bound when earlier critical values are raised while $t_n$ stays fixed?

Our main comparison, Theorem~\ref{th:comparison}, shows that independent
uniforms remain extremal whenever $t_j/j$ is nonincreasing. The sharp
bound now depends on the full sequence. It strictly exceeds $t_n$ for
every nonlinear sequence in this class. We tabulate the probabilities of avoiding all crossings,
with one row per threshold and one column per sample size.
The main step proves convexity along each row. A binomial identity
at the last nonzero entry explains why the ratios $t_j/j$ arise.

The motivating application is the support line of \citet{soloff}.
A scientist who follows up the last discovery on a ranked list may
care about the chance that this particular discovery is false.
The boundary false discovery rate measures the probability that the
procedure rejects at least one hypothesis and ends with a true null.
The usual false discovery rate is the expected proportion of false
discoveries among all rejections, with proportion zero for an empty list. Theorem~\ref{th:main} gives the
exact worst-case boundary risk of the original support line. The proof bounds the risk by a crossing probability and places
the alternatives just below the smallest null to achieve equality.

\newpage
\paragraph{Related work.}
For uniform margins under pointwise positive regression dependence,
\citet[eq.~(1.2)]{sarkar} gives the Simes bound $t_n$ when $t_j/j$
is nondecreasing. The two ratio conditions meet at linear thresholds.
For the shifted linear sequence in the support-line problem, the
independent crossing probability follows from \citet[eq.~(4.4)]{fr}.
The issue here is whether a dependent null vector can increase it.
Section~\ref{sec:swap} explains why the capped-sum comparison of
\citet[Lemma~3.1]{ramdas} does not apply directly.

For two tests, \citet[Proposition~3]{mostow} prove control under
positive regression dependence of the full vector on the true nulls.
Inflation has been demonstrated for discrete conformal $p$-values
\citep[Proposition~1]{gao} and for independent density-compound
$p$-values \citep[Proposition~3.3]{zhu}. In the latter construction
the first null need not be superuniform. Under arbitrary dependence,
\citet[Theorem~3.4]{zhang} use closed testing to control a generalized
boundary error. We keep the original support line, require each null
to be valid, and optimize over the dependence structures specified below.

\section{Two sharp bounds}\label{sec:results}

\subsection{The last rejection of the support line}\label{sec:rule}

Consider $m=n+k$ hypotheses with fixed labels, $n\ge1$ true nulls and
$k\ge0$ alternatives. Write $U=(U_1,\ldots,U_n)$ for the null $p$-values
and $V=(V_1,\ldots,V_k)$ for the others. Order the pooled $p$-values as
$P_{(1)}\le\cdots\le P_{(m)}$, breaking ties by a fixed ordering of
the labels. Set $P_{(0)}=0$. At input level $0<\alpha<1$ the support line
rejects through rank
\begin{equation}\label{eq:sl}
 R=\max\operatorname*{arg\,max}_{0\le r\le m}
       \{r\alpha/m-P_{(r)}\}.
\end{equation}
The outer maximum selects the last maximizer, including in a tie with
rank zero. Write
\[
 \bfdr=\Prb\{R>0,\ \text{the hypothesis at rank }R\text{ is a true null}\}.
\]
This probability is unconditional. If all $m$ $p$-values are
mutually independent and each $U_i$ is exactly uniform on $(0,1)$,
then $\bfdr=n\alpha/m$ by \citet[Theorem~6]{xiang}.

We assume \emph{superuniform} nulls, $\Prb(U_i\le u)\le u$ for
$0\le u\le1$. Unless specified otherwise, $U$ alone satisfies weak
positive regression dependence on a subset (PRDS) as in
\citet[Definition~3.3]{bdr}, with the subset being the entire null family.
For every $i$ and every increasing Borel set $D\subseteq[0,1]^n$,
\begin{equation}\label{eq:prds}
 t\longmapsto \Prb(U\in D\mid U_i\le t)
\end{equation}
is nondecreasing wherever defined. Pointwise PRDS conditions on $U_i=t$
\citep{by} and implies \eqref{eq:prds} by averaging. Monotonicity is coordinatewise and weak unless specified. The alternatives
may depend arbitrarily on each other and on the nulls.

\begin{theorem}[Sharp boundary risk]\label{th:main}
For fixed $n,k,\alpha$ as above, the maximum of $\bfdr$ over all such
joint laws is
\begin{equation}\label{eq:bound}
 B_{n,k}(\alpha)=1-(1-\alpha)(1-k\alpha/m)^{n-1}.
\end{equation}
A joint density attains the maximum with independent uniform nulls and
pointwise PRDS on \emph{every} coordinate of the full vector.
\end{theorem}

\newpage
The maximum exceeds $\alpha$ precisely when $n\ge2$ and $k\ge1$.
Thus three continuous $p$-values suffice for inflation. At $\alpha=0.05$,
the maxima for $(n,k)=(2,1)$ and $(50,50)$ are $79/1200$ (about
$6.58\%$) and $72.52\%$, respectively. Under mutual independence of all
$m$ $p$-values with exactly uniform nulls, the corresponding risks are
$1/30$ and $2.5\%$. Section~\ref{sec:ind} shows why both parts of this
benchmark matter.

\subsection{A comparison for ordered \texorpdfstring{$p$}{p}-values}\label{sec:comparison}

Let $0=t_0<t_1<\cdots<t_n<1$ and write
\[
 \cross_t(U)=\bigcup_{j=1}^n\{U_{(j)}\le t_j\},\qquad
 \pi(t)=\Prb\{\cross_t(Z)\},
\]
where $Z_1,\ldots,Z_n$ are independent uniforms on $(0,1)$. We refer to
$\cross_t$ as a crossing, including equality at a threshold.

\begin{theorem}[Sharp crossing inequality]\label{th:comparison}
Suppose $U$ has superuniform margins and satisfies weak PRDS
\eqref{eq:prds}. If
\begin{equation}\label{eq:ratios}
 \frac{t_1}{1}\ \ge\ \frac{t_2}{2}\ \ge\ \cdots\ \ge\ \frac{t_n}{n},
\end{equation}
then
\begin{equation}\label{eq:compare}
 \Prb\{\exists j:\ U_{(j)}\le t_j\}\ \le\
 \Prb\{\exists j:\ Z_{(j)}\le t_j\}=\pi(t).
\end{equation}
Independent uniforms attain this bound. The margins may have atoms
and the coordinates need not be exchangeable.
\end{theorem}

Concave thresholds, defined by nonincreasing spacings $t_j-t_{j-1}$,
satisfy \eqref{eq:ratios} because $t_j/j$ is the average of the first
$j$ spacings. The converse fails. For $t=(0.3,0.4,0.6)$ the ratios are
$0.3,0.2,0.2$ and the spacings are $0.3,0.1,0.2$. The sharp crossing
probability is $87/125$ by \eqref{eq:thin}--\eqref{eq:iid}.

\paragraph{How far can the bound be from the Simes level?}
For linear thresholds, $\pi(t)=t_n$. For every other sequence satisfying
\eqref{eq:ratios},
\begin{equation}\label{eq:gap}
 \pi(t)-t_n\ \ge\ (nt_1-t_n)(1-t_n)^{n-1}>0.
\end{equation}
Indeed, $t_j\ge jt_n/n$ for all $j$, strictly at $j=1$.
A crossing of the linear thresholds is also a crossing of $t$.
If exactly one uniform lies in $(t_n/n,t_1]$ and all others exceed
$t_n$, only the latter crossing occurs. The probability of this
additional event gives \eqref{eq:gap}.

For example, consider the global test with thresholds
$t_j=c(j/n)^\rho$ for $0<\rho<1$. To obtain size $q\in(0,1)$ under
\eqref{eq:prds}, choose $c$ so that $\pi(t)=q$. This gives the exact
worst-case size. Such a $c$ is unique since the independent crossing
probability is continuous in $c$, runs from zero to one and is strictly
increasing. For $0<c<c'<1$, the event that one uniform lies in
$(cn^{-\rho},c'n^{-\rho}]$ and all others exceed $c'$ proves strict increase.

\newpage
\section{Proof of the crossing inequality}\label{sec:proofcross}

\subsection{Noncrossing probabilities and discrete convexity}

For $1\le j\le n$ and any integer $r\ge0$, let $g_j(r)$ be the
probability that $r$ independent uniform points on $(0,t_j)$ have
fewer than $i$ points in $(0,t_i]$ for each $1\le i\le j$.
Then $g_j(0)=1$, $g_j(r)=0$ for $r\ge j$, and $g_j$ is nonincreasing
because adding a point can only create crossings. In particular,
$g_1(r)=\ind_{\{r=0\}}$. For $j\ge2$, condition on the number of
points below $t_{j-1}$. Given that number, the points there form an
independent uniform sample on $(0,t_{j-1})$. Consequently
\begin{equation}\label{eq:thin}
 g_j(r)=\ind_{\{r<j\}}\E g_{j-1}\big(\Bin(r,t_{j-1}/t_j)\big).
\end{equation}
Here $\Bin(r,p)$ denotes a binomial random variable with $r$ trials
and success probability $p$. For related recursions for the joint law of independent order statistics,
see \citet{vd}. Conditioning at the last threshold gives
\begin{equation}\label{eq:iid}
 \pi(t)=1-\E g_n\big(\Bin(n,t_n)\big).
\end{equation}

Write $\Delta g(r)=g(r+1)-g(r)$. The key property is that the loss
$g_j(r)-g_j(r+1)$ from adding a point decreases with the current count.

\begin{lemma}[Convexity in the count]\label{lem:convex}
Under \eqref{eq:ratios}, each $g_j$ satisfies
$\Delta^2 g_j(r)\ge0$ for all integers $r\ge0$.
For $j\ge2$, writing $p=t_{j-1}/t_j$, we have
\begin{equation}\label{eq:cut}
 \frac{g_j(j-1)}{g_j(j-2)}
 \le \frac{(j-1)(1-p)}{(j-1)-(j-2)p}\le\frac12.
\end{equation}
\end{lemma}

\begin{proof}
The assertion for $g_1$ is immediate. Assume $j\ge2$ and that
$f=g_{j-1}$ is convex. For $b(r)=\E f(\Bin(r,p))$, adding two independent
Bernoulli trials gives
\[
 \Delta^2 b(r)=p^2\E\Delta^2 f(\Bin(r,p))\ge0.
\]
Since $g_j$ agrees with $b$ up to $j-1$, convexity follows for
$r\le j-3$. For $r\ge j-1$ it follows from the zero tail of $g_j$.
At $r=j-2$ the truncation in \eqref{eq:thin} matters. We need
$2g_j(j-1)\le g_j(j-2)$.

Put $L=j-1$. Since $f(L)=0$ and $f$ is convex, the sequence
\[
 h(s)=\frac{f(s)}{L-s}
     =\frac{1}{L-s}\sum_{a=s}^{L-1}\{f(a)-f(a+1)\},
       \qquad 0\le s<L,
\]
is nonincreasing. Indeed, the average drops its largest summand as
$s$ increases. Let $B\sim\Bin(L-1,p)$ and $B'\sim\Bin(L,p)$.
The binomial mass identity
\[
 (L-s)\Prb(B'=s)=L(1-p)\Prb(B=s),\qquad 0\le s<L,
\]
and $f(L)=0$ yield
\begin{align*}
 g_j(j-1)&=\E f(B')=L(1-p)\E h(B),\\
 g_j(j-2)&=\E f(B)=\E[(L-B)h(B)]\\
          &\ge \{L-(L-1)p\}\E h(B).
\end{align*}
For the inequality, take an independent copy $\widetilde B$. Twice
the covariance of $L-B$ and $h(B)$ is the expectation of the
nonnegative product $(\widetilde B-B)\{h(B)-h(\widetilde B)\}$.
The expectation $\E h(B)$ is positive since $\Prb(B=0)>0$ and
$f(0)=1$. Division gives the first inequality in \eqref{eq:cut}.
The second is equivalent to $jp\ge j-1$, exactly the condition
$t_{j-1}/(j-1)\ge t_j/j$. This completes the induction.
\end{proof}

\subsection{Replacing the counts}\label{sec:swap}

\citet[Lemma~3.1]{ramdas} compares expected capped sums
$\min\{C,\sum_i f_i(U_i)\}$, where $C>0$ and the $f_i$ are
nonnegative and nonincreasing. Already for $n=2$ the crossing indicator
has no such representation. Let $I=(t_1,t_2]$ and $J=(t_2,1]$.
The indicator vanishes on $I\times J$ and $J\times I$, so both summands
would have to vanish on $I$. Yet it equals one on $I\times I$.
We instead keep the constraints at all higher thresholds while changing
the count at just one threshold.

\begin{proof}[Proof of Theorem~\ref{th:comparison}]
\emph{Step 1. Uniform margins.}
Suppose first that each $U_i$ is uniform. For $1\le j\le n$ put
\[
 N_j=\#\{i:U_i\le t_j\},\qquad
 A_j=\bigcap_{\ell=j}^n\{N_\ell<\ell\}.
\]
Also let $t_{n+1}=1$, $N_{n+1}=n$ and $A_{n+1}=\Omega$.
Fix $j$ and write $p=t_j/t_{j+1}$. We claim that
\begin{equation}\label{eq:swap}
 \E[\ind_{A_{j+1}}g_j(N_j)]\ \ge\
 \E[\ind_{A_{j+1}}g_j(\Bin(N_{j+1},p))],
\end{equation}
where the binomial trials on the right are independent conditional on $U$.

Replace the summands $\ind_{\{U_i\le t_j\}}$ in $N_j$ one at a time by
$B_i\ind_{\{U_i\le t_{j+1}\}}$, where the $B_i$ are independent
Bernoulli$(p)$ variables independent of $U$. Leave $A_{j+1}$ unchanged.
Fix the preceding coin flips. Let $s$ be the sum of the contributions of
the other coordinates in the partially replaced count. It is a
nonincreasing function of $U_{-i}$, the vector with coordinate $i$ removed.

On $\{U_i>t_{j+1}\}$ the old and new contributions are both zero.
On $\{U_i\le t_{j+1}\}$, coordinate $i$ contributes one to every
$N_\ell$ for $\ell\ge j+1$. Thus $A_{j+1}$ coincides there with
the increasing event of the other coordinates
\[
 D=\bigcap_{\ell=j+1}^n
     \left\{1+\sum_{a\ne i}\ind_{\{U_a\le t_\ell\}}<\ell\right\},
\]
with an empty intersection interpreted as $\Omega$.
Set $H=\ind_D\{g_j(s)-g_j(s+1)\}$. Since $g_j$ is nonincreasing and
convex, its loss from one extra point is nonnegative and nonincreasing
in $s$. Hence $H$ is nonnegative and nondecreasing in $U_{-i}$.
The expectation before this replacement minus the expectation after it is
\begin{align*}
 &\E\big[H\{p\ind_{\{U_i\le t_{j+1}\}}-\ind_{\{U_i\le t_j\}}\}\big]\\
 &\qquad=t_j\{\E[H\mid U_i\le t_{j+1}]-\E[H\mid U_i\le t_j]\}\ge0.
\end{align*}
Uniformity gives the equality. Applying \eqref{eq:prds} to the upper
level sets of $H$ gives the inequality. Averaging over the preceding
flips and performing all $n$ replacements proves \eqref{eq:swap}.

\emph{Step 2. Iteration.}
The left side of \eqref{eq:swap} at $j=1$ is $\Prb(A_1)$ since
$g_1(N_1)=\ind_{\{N_1=0\}}$. For $j<n$, the right side equals
$\E[\ind_{A_{j+2}}g_{j+1}(N_{j+1})]$ by \eqref{eq:thin} and
$A_{j+1}=A_{j+2}\cap\{N_{j+1}<j+1\}$. This is precisely the next
left side. Therefore
\[
 1-\Prb\{\cross_t(U)\}=\Prb(A_1)
 \ \ge\ \E g_n(\Bin(n,t_n))=1-\pi(t).
\]
For later use, the only dependence property needed in Step~1 was that
$\E[h(U_{-i})\mid U_i\le u]$ is nondecreasing in $u$ for every
bounded increasing Borel function $h$.

\newpage
\emph{Step 3. Superuniform margins, including atoms.}
Let $F_i$ be the distribution function of $U_i$. Take independent uniforms
$T_1,\ldots,T_n$ independent of $U$ and use
the distributional transform \citep{rusch}
\begin{equation}\label{eq:pit}
 Y_i=F_i(U_i-)+T_i\{F_i(U_i)-F_i(U_i-)\}.
\end{equation}
For $0<u<1$ let $x=\inf\{v:F_i(v)\ge u\}$. The event $Y_i\le u$
includes all probability mass below $x$ and mass $u-F_i(x-)$ at $x$,
up to null sets. Thus $Y_i$ is uniform. Moreover
$Y_i\le F_i(U_i)\le U_i$ almost surely.

Fix a bounded increasing Borel function $h$ and let
$M(u)=\E[h(Y_{-i})\mid Y_i\le u]$, $0<u\le1$.
Integrating out $T_{-i}$ gives an increasing function of $U_{-i}$
because \eqref{eq:pit} is nondecreasing in each original coordinate
for fixed auxiliary uniforms. At any $u=F_i(x)>0$,
$\{Y_i\le u\}=\{U_i\le x\}$ almost surely, by inclusion and equality
of probabilities. Thus \eqref{eq:prds} orders $M$ on the positive
range of $F_i$. Since $Y_i$ is uniform and $h$ is bounded, $uM(u)$ is
Lipschitz, so the ordering extends to all positive limit points.

The remaining intervals are the gaps $(l,r)=(F_i(x-),F_i(x))$
at atoms. With $K(u)=uM(u)$ and $K(0)=0$, independence of $T_i$ gives
\[
 K(u)=\frac{r-u}{r-l}K(l)+\frac{u-l}{r-l}K(r),
 \qquad l<u<r.
\]
For $l>0$, this makes $M(u)$ a weighted average of $M(l)$ and $M(r)$
with increasing weight $r(u-l)/\{u(r-l)\}$ on $M(r)$. For $l=0$ it
is constant. Hence $M$ is nondecreasing, exactly as needed in Step~1.
Applying Steps~1 and~2 to $Y$ and using $Y_i\le U_i$ completes the proof.
\end{proof}

\subsection{What the shape condition does}\label{sec:limits}

For $n=2$, condition \eqref{eq:ratios} is necessary for
\eqref{eq:compare} to hold for all weak PRDS vectors. If $t_2>2t_1$, two identical uniforms satisfy pointwise PRDS
and cross with probability $t_2$, whereas
\[
 \pi(t)=1-(1-t_1)^2+(t_2-t_1)^2
       =t_2-(1-t_2)(t_2-2t_1)<t_2.
\]
In higher dimensions a direct check can go beyond the ratio condition.

\begin{corollary}[A finite sufficient condition]\label{cor:check}
For $0<t_1<\cdots<t_n<1$, define $g_j$ by \eqref{eq:thin}. If
\[
 2g_j(j-1)\le g_j(j-2)\qquad(2\le j\le n),
\]
then \eqref{eq:compare} holds for every superuniform weak PRDS vector.
\end{corollary}

\begin{proof}
These inequalities are exactly the truncation checks in the induction
of Lemma~\ref{lem:convex}. All other second differences follow from
binomial averaging or the zero tail. The replacements only use convexity
and monotonicity of the rows.
\end{proof}

For $t=(1/4,3/10,1/2)$, the last two ratios are $3/20<1/6$.
Nevertheless, $g_2(1)=1/6$, $g_3(1)=1/2$ and $g_3(2)=6/25$ pass
both checks. Formula \eqref{eq:iid} gives $\pi(t)=239/400$.

\paragraph{A shortcut for the support line.}
If $t_i=a+id$ for $i\ge1$, with $a\ge0$ and $d>0$, put
$b_j=jd/(a+jd)$. For $0\le r\le j$,
\[
 g_j(r)=(1-r/j)b_j^r.
\]
Indeed, all $r$ points must exceed $a$, after which the Simes identity
on $(a,a+jd)$ gives conditional probability $1-r/j$. The formula
also holds for $r=0$. Thus for $0\le r\le j-2$,
\[
 \Delta^2g_j(r)/b_j^r=(1-r/j)(1-b_j)^2+2b_j(1-b_j)/j\ge0.
\]
Together with the zero tail this verifies convexity directly.

\section{From a crossing to a false last rejection}\label{sec:support}

\subsection{Proof of Theorem~\ref{th:main}}\label{sec:mainproof}

Put $d=\alpha/m$ and $a=kd$. If the last rejection is the $j$th
null, its rank $R$ is at most $k+j$ and its score in \eqref{eq:sl}
is nonnegative. Thus $U_{(j)}\le Rd\le a+jd$. Every boundary error
therefore implies
\begin{equation}\label{eq:cross}
 E=\{U_{(j)}\le a+jd\text{ for some }1\le j\le n\}.
\end{equation}
For the linear step-up rule of \citet{bh} with $k$ zero alternatives,
$E$ is exactly the event of a false rejection
\citep[cf. eq.~(3) of][]{sgf}. For the support line those zeros give rank
$k$ a score of $kd$, so a crossing alone need not put a null last.

\begin{proof}[Proof of Theorem~\ref{th:main}]
\emph{Upper bound.}
The critical values $t_j=a+jd$ satisfy $t_j/j=d+a/j$ and $t_n=\alpha$.
Theorem~\ref{th:comparison} shows that independent uniforms maximize
$\Prb(E)$. For these uniforms, the probability of no crossing is
\begin{equation}\label{eq:ind}
 \Prb(E^c)=(1-\alpha)(1-a)^{n-1}.
\end{equation}
This is \citet[eq.~(4.4)]{fr} with $i=0$, $\beta=\alpha$ and
$\tau=d$, since $\alpha-(n-j)d=a+jd$.
For a direct verification, $E^c$ requires all nulls to exceed $a$,
an event of probability $(1-a)^n$. Conditional on that event, the
variables $(U_i-a)/(1-a)$ are independent uniforms. By the identity of
\citet{simes}, the probability that all their order statistics exceed
the respective thresholds $jd/(1-a)$ is $1-nd/(1-a)$. Multiplication
gives \eqref{eq:ind} since $a+nd=\alpha$.

\emph{Attainment.}
Take independent uniform nulls and put $X=\min_i U_i$. For $k=0$ any
rejection is a boundary error, so $E$ gives equality. For $k>0$, define
\begin{equation}\label{eq:attain}
 V_\ell=XW_\ell,\qquad W_\ell\overset{\rm iid}{\sim}
    \operatorname{Unif}(1-\varepsilon,1),\qquad 0<\varepsilon<d,
\end{equation}
where the multipliers are independent of $U$. Almost surely all $k$
alternatives precede $X$. If an alternative $V_\ell$ has rank $r\le k$,
its score falls short of the score at $X$ by
\[
 \{(k+1)d-X\}-(rd-V_\ell)
   =(k+1-r)d-(X-V_\ell)>d-\varepsilon>0.
\]
The null scores are exactly $a+jd-U_{(j)}$. Consequently $E$ is the
boundary error event, including a tie of the best null score with zero.
This proves attainment of \eqref{eq:bound}.

\emph{Density and positive regression dependence.}
For $k>0$, conditional on $U$, the vector $V$ is uniform on
$((1-\varepsilon)X,X)^k$. This gives a joint density. To condition on
one null, hold the other nulls and all multipliers fixed. Increasing the
specified null can only increase $X$ and therefore every $V_\ell$.
This coupling proves pointwise PRDS on all null coordinates.

For $0<v<1$, Bayes' formula gives the density of $X$ given $V_\ell=v$.
Since $X$ has density $n(1-x)^{n-1}$ and $V_\ell$ given $X=x$ is
uniform on $((1-\varepsilon)x,x)$, this density is proportional to
\[
 \frac{(1-x)^{n-1}}{x}\,
 \ind_{\{v<x<\min(v/(1-\varepsilon),1)\}}.
\]
Both endpoints are nondecreasing in $v$. Moving the interval to the
right removes mass only at the lower end and adds mass only at the upper
end. Hence the conditional quantiles of $X$ are nondecreasing in $v$.

Given $X=x$ and $V_\ell=v$, the index of the minimum is uniform on
$\{1,\ldots,n\}$. The remaining nulls are independent uniforms on
$(x,1)$, and the remaining multipliers retain their independent laws.
Indeed, conditional on $X$, the specified alternative gives information
only about $W_\ell$. Couple $X$ by conditional quantiles and reuse the
minimum index, independent uniform draws for the other nulls, and
remaining multipliers as $v$ increases. Every coordinate is then
nondecreasing, proving pointwise PRDS on the alternative coordinates.
\end{proof}

For $n=2$, $k=1$ and $\alpha=0.05$, the event $E$ occurs if the smaller
null is at most $1/30$ or if both are at most $1/20$. Under
\eqref{eq:attain} its probability is
$1-(1-1/30)^2+(1/20-1/30)^2=79/1200$.

\paragraph{Why conditioning alone does not give the upper bound.}
The calculation of \eqref{eq:ind} conditions on all nulls exceeding $a$.
Such conditioning can destroy weak PRDS. On the nine equal squares of
$(0,1)^2$ take a density constant on each square, with cell probabilities
in increasing coordinate order
\[
 \frac{1}{24}\begin{pmatrix}4&3&1\\3&2&3\\1&3&4\end{pmatrix}.
\]
The margins are uniform. In each direction, the row or column
distributions increase stochastically, so pointwise PRDS holds.
Yet for $A=\{\min(U_1,U_2)>1/3\}$,
\[
 \Prb(U_2>2/3\mid A,U_1\le2/3)=3/5>7/12=\Prb(U_2>2/3\mid A).
\]
This contradicts \eqref{eq:prds} under the conditional law.
The replacements in Section~\ref{sec:swap} avoid this conditioning.

\subsection{Mutual independence with conservative nulls}\label{sec:ind}

The exact benchmark $n\alpha/m$ requires care. Superuniformity alone
does not guarantee this benchmark under independence, as discussed by
\citet[Section~5.4]{xiang}. In fact, with superuniform nulls, the entire
maximum in Theorem~\ref{th:main} can be reached under mutual independence.

\begin{proposition}\label{prop:ind}
For each $n,k,\alpha$ in Theorem~\ref{th:main} there exist $m$ mutually
independent, absolutely continuous $p$-values with identically distributed
superuniform nulls such that $\bfdr=B_{n,k}(\alpha)$.
\end{proposition}

\begin{proof}
The case $k=0$ follows from independent uniforms. Suppose $k>0$ and
put $b=a+d/2$ and $c=a+d$. Draw each alternative uniformly on $(a,b)$
and each null from the distribution function
\[
 F(u)=
 \begin{cases}
 0, &0\le u\le b,\\
 c(u-b)/(c-b), & b<u<c,\\
 u, &c\le u\le1.
 \end{cases}
\]
Use mutually independent draws throughout. The distribution is absolutely
continuous, and $u-F(u)=b(c-u)/(c-b)\ge0$ on $(b,c)$. All alternatives
precede the nulls and have strictly negative scores since $rd\le a$ at
each of their ranks. The null scores are $a+jd-U_{(j)}$. Thus, again,
the boundary error event equals $E$.

All thresholds $a+jd$ in \eqref{eq:cross} are at least $c$, so
$F(a+jd)=a+jd$ for every $j$. The counts in the intervals cut out by
these thresholds have the same multinomial law as for independent
uniforms. Formula \eqref{eq:ind} now proves the claim.
\end{proof}

Table~\ref{tab:risks} separates the two constructions. With uniform
nulls, \eqref{eq:attain} introduces dependence on the alternatives.
Proposition~\ref{prop:ind} retains independence and changes the null margins.

\begin{table}[tbp]
\centering
\caption{Boundary false discovery rates at $\alpha=0.05$. Entries are
percentages, rounded to two decimal places. The last two rows attain
the maximum under weak PRDS.}\label{tab:risks}
\smallskip
\renewcommand{\arraystretch}{1.12}
\begin{tabular*}{\linewidth}{@{\extracolsep{\fill}}llrr@{}}
\toprule
Dependence & Null margins & $(n,k)=(2,1)$ & $(50,50)$\\
\midrule
All independent & Uniform & 3.33 & 2.50\\
Construction \eqref{eq:attain} & Uniform & 6.58 & 72.52\\
All independent & Conservative (Prop.~\ref{prop:ind}) & 6.58 & 72.52\\
\bottomrule
\end{tabular*}
\end{table}

\subsection{Familywise error and unrestricted dependence}\label{sec:other}

The probability of \emph{any} false rejection has the same sharp maximum
\eqref{eq:bound} for the support line and the linear step-up rule.
Indeed, the latter rejects through the last rank with nonnegative score,
so it includes all support-line rejections. If it rejects $r$ hypotheses
including $j\ge1$ true nulls, then
$U_{(j)}\le P_{(r)}\le rd\le(k+j)d$. Thus both familywise error events
are contained in $E$. Under the construction in Theorem~\ref{th:main},
$E$ itself implies a false last rejection, giving equality for both rules.

If we drop \eqref{eq:prds} while retaining superuniform margins, the sharp
maximum of $\bfdr$ becomes
\begin{equation}\label{eq:arbitrary}
 \min\{1, n\alpha(k+H_n)/m\},\qquad H_n=\sum_{j=1}^n 1/j .
\end{equation}
Indeed, for $t_0=0$ and $t_j=(k+j)d$, the bound of
\citet[Lemma~3.1]{lr} gives
\[
 \Prb(E)\le n\sum_{j=1}^n (t_j-t_{j-1})/j=nd(k+H_n),
\]
with equality attainable when the right side is at most one.

Here is an explicit way to transfer sharpness to the boundary risk.
Let $\beta=\min\{\alpha,m/[n(k+H_n)]\}$, $s_0=0$ and
$s_j=(k+j)\beta/m$ for $1\le j\le n$. Draw $J$ with probabilities
\[
 \Prb(J=j)=n(s_j-s_{j-1})/j\quad(1\le j\le n),\qquad
 \Prb(J=0)=1-n\beta(k+H_n)/m .
\]
Given $J=j>0$, select a uniform subset of $j$ indices and draw their
nulls uniformly on $(s_{j-1},s_j)$. Draw every unselected null uniformly
on $(s_n,1)$, including all nulls when $J=0$. Use independent draws
conditional on the subset. Each null falls in $(s_{j-1},s_j)$ with
probability $\Prb(J=j)j/n=s_j-s_{j-1}$, hence has a uniform margin.

Whenever $J>0$, a crossing occurs at input $\beta$ and therefore
at input $\alpha$. Thus $\Prb(E)\ge\Prb(J>0)$, and $\Prb(J>0)$ equals
the upper bound in \eqref{eq:arbitrary}. Applying \eqref{eq:attain} at the
original input makes each crossing a false last rejection. The resulting
law has a density because the null law is a finite mixture of densities
and, for $k>0$, the conditional law of the alternatives also has a density.

\clearpage
\section{Calibrating the support line}\label{sec:calibration}

When the number of nulls is unknown, the sharp risk at input $\alpha$ is
\[
 B_m(\alpha)=\max_{0\le k<m}B_{m-k,k}(\alpha),
\]
with the maximum over integers. For a target $q\in(0,1)$ the largest
uniformly safe input $\alpha_m(q)$ is the unique solution of
$B_m(\alpha)=q$. Indeed, each function in the maximum is continuous
and strictly increasing from zero to one, and Theorem~\ref{th:main}
gives attainment at every level.

If $k$ is known, simply solve $B_{m-k,k}(\alpha)=q$.
For $k=0$ or $n=1$ this gives $\alpha=q$.
For $m=3$ with unknown labels, the worst case occurs at $k=1$ and gives
$\alpha_3(q)=2-\sqrt{4-3q}$. For $m=100$ and $q=0.05$,
the solution lies in $[0.002010450878,0.002010450879)$.
One may bisect in $\alpha$ and find the maximizing $k$ by a second
binary search. In fact, for fixed $\alpha$ and $d=\alpha/m$,
extend $k$ to the real interval $[0,m-1]$. Then
\[
 \frac{\mathrm d^2}{\mathrm d k^2}\log(1-B_{m-k,k}(\alpha))
   =\frac{d\{2-d(m-1+k)\}}{(1-kd)^2}>0,
\]
so the forward differences of the log survival probability increase.

Table~\ref{tab:cal} gives safe inputs on a grid of mesh $10^{-8}$.
Each displayed input $u$ satisfies $B_m(u)\le0.05<B_m(u+10^{-8})$,
as can be checked by rational arithmetic in \eqref{eq:bound}.

\begin{table}[htbp]
\centering
\caption{Calibration for unknown labels and target boundary risk $0.05$.
The middle row gives the worst-case risk at the unadjusted input.}
\label{tab:cal}
\smallskip
\renewcommand{\arraystretch}{1.12}
\begin{tabular*}{\linewidth}{@{\extracolsep{\fill}}lrrrrr@{}}
\toprule
$m$ & 3 & 10 & 20 & 50 & 100\\
\midrule
$B_m(0.05)$ & $6.58\%$ & $14.15\%$ & $24.36\%$ & $48.26\%$ & $72.52\%$\\
Safe input $u$ & 0.03785831 & 0.01700059 & 0.00930039 & 0.00394144 & 0.00201045\\
\bottomrule
\end{tabular*}
\end{table}

For fixed $\alpha$ and $k/m\to x\in(0,1)$, the maximum risk tends to one
exponentially fast since
\[
 m^{-1}\log(1-B_{m-k,k}(\alpha))\longrightarrow
 (1-x)\log(1-x\alpha)<0.
\]
In the opposite direction, a fixed target risk leads to a vanishing input.

\begin{corollary}\label{cor:cal}
For $q\in(0,1)$ fixed,
\begin{equation}\label{eq:cal}
 m\alpha_m(q)\longrightarrow -4\log(1-q).
\end{equation}
\end{corollary}
\begin{proof}
For fixed $c>0$, write $x=k/m$. Uniformly over the grid of $k$,
\begin{align*}
 \log(1-B_{m-k,k}(c/m))
 &=\log(1-c/m)+(m-k-1)\log(1-cx/m)\\
 &=-cx(1-x)+O_c(m^{-1}).
\end{align*}
The maximum of $x(1-x)$ over this grid tends to $1/4$.
Thus $B_m(c/m)\to1-\exp(-c/4)$.
Bracketing the root with $c$ on either side of
$-4\log(1-q)$ proves \eqref{eq:cal}.
\end{proof}

\section*{Funding}
Chikun Li acknowledges support from the National Natural Science
Foundation of China under Grant No.~12401373.

\clearpage
\phantomsection
\addcontentsline{toc}{section}{References}
\setlength{\bibsep}{4pt plus 1pt minus 1pt}

\end{document}